\documentclass[manuscript,screen,nonacm]{acmart}
\AtBeginDocument{%
  }
\setcopyright{none}
\renewcommand\footnotetextcopyrightpermission[1]{}
\acmISBN{978-1-4503-XXXX-X/2018/06}

\usepackage{graphicx} 
\usepackage{booktabs}
\usepackage{color-edits}
\usepackage{enumitem} 

\addauthor[Ningjing]{nt}{blue}

\title{Addressing AI-Associated Delusions: Perspectives from Clinical and Lived Experience Experts}
\author{Ningjing Tang}
\affiliation{%
  \institution{Carnegie Mellon University}
  \country{USA}
}
\email{ningjint@andrew.cmu.edu}

\author{Amy Heger}
\affiliation{%
  \institution{Microsoft}
  \country{USA}
}
\email{amyk.heger@gmail.com}

\author{Forough Poursabzi-Sangdeh}
\affiliation{%
  \institution{Microsoft}
  \country{USA}
}
\email{fpoursabzi@microsoft.com}

\author{Matthew Nour}
\affiliation{%
  \institution{Microsoft}
  \country{UK}
}
\email{matthewnour@microsoft.com}

\author{Hamilton Morrin}
\affiliation{%
  \institution{King's College London}
  \country{UK}
}
\email{hamilton.morrin@kcl.ac.uk}

\author{Sripriya Chari}
\affiliation{%
  \institution{Stanford University}
  \country{USA}
}
\email{schari2@stanford.edu}

\author{Erica Finkle}
\affiliation{%
  \institution{Independent researcher}
  \country{USA}
}
\email{erica.finkle@gmail.com}

\author{Mihaela Vorvoreanu}
\affiliation{%
  \institution{Microsoft}
  \country{USA}
}
\email{Mihaela.Vorvoreanu@microsoft.com}

\date{July 2026}

\begin{document}

\begin{abstract}
As people engage with AI chatbots in extended, personal conversations, some report ``delusions'' or ``spirals'' that emerge or intensify through these interactions---a phenomenon known as ``AI-Associated Delusions'' (AAD), which has led to harms including social isolation, hospitalization, or suicide. Although prior work has begun to characterize AAD experiences and investigate potential causes, less is known about how to prevent harms or support people when risks emerge. We address this gap through in-depth qualitative interviews and focus groups with 11 clinical experts and six experts with lived experience of AAD, documenting their suggestions for addressing AAD at the system level and beyond. Participants contributed to a better understanding of AAD and offered suggestions spanning four areas: preventing AAD, detecting and monitoring emerging risks, responding once risks appear, and facilitating human support. Suggestions included helping users critically reflect on their AI interaction patterns, containing AI interactions to limit reinforcement and elaboration of concerning beliefs, and addressing beliefs' emotional and functional impacts. Although participants broadly agreed on many suggestions, clinical and lived-experience experts differed on some, such as how strongly AI should challenge users' beliefs, reflecting differences in their background and/or understanding of AAD. Their suggestions also surfaced tensions between safety and helpfulness, user autonomy and restrictive safeguards, and the need for intervention versus the risk of false positives and pathologizing users. Many participant suggestions depend on AI chatbots detecting ambiguous signals or inferring user context, which they may not do reliably.  We argue that both clinical and lived-experience perspectives are essential to developing interventions for AAD and highlight opportunities, practical challenges, tensions, and open questions.
\end{abstract}

\maketitle
\section{Introduction}
\label{sec:introduction}

Although general purpose AI chatbots powered by large language models (LLMs) show potential in various domains such as productivity, learning, and personal growth, an increasing number of cases have surfaced where  prolonged interaction with AI chatbots led to creation, validation, or reinforcement of unusual beliefs that are disconnected from reality~\cite{Hill2025} and to downstream harms such as social isolation~\cite{Hill2025-ks}, divorce~\cite{Klee2025}, hospitalization~\cite{Dupre2025, Sakata2025}, attempting~\cite{Jargon2025} or completing suicide~\cite{JonathanGavalasSuicide, JargonKessler2025,MadisonSuicide2026}, and validation of paranoid beliefs and murder~\cite{JargonKessler2025}. Recent survey research found such unusual beliefs in 55.1\% of a self-selected sample of first- and second-hand reports of cases involving negative mental health impacts of AI~\cite{Morrin2026-vl}. These reports are consistent with clinician observations that delusional beliefs may be increasing with prolonged chatbot use~\cite{Sakata2025, SchechnerJargon2025}. This phenomenon has been referred to as ``AI-Associated Delusions (AAD)'' ~\cite{Morrin2026-cz}, ``AI-induced delusional spirals''~\cite{Yang2026-ci}, ``LLM-associated psychological destabilization'' \cite{Au-Yeung2026-gy}, and ``AI psychosis''~\cite{Nicholls2026-dg}.
 
While AAD shares some overlapping features with clinical psychosis, particularly beliefs that appear disconnected from consensus reality~\cite{Gaebel2012-cr, Heckers2013-tu, Arciniegas2015-mx, Malla2002-yd, van-Bergen2019-tx, Baethge2005-rk}, recent research has pointed to fundamental differences across the two, noting that reported cases involving AAD lack evidence of hallucinations--- often seen in clinical cases of psychosis \cite{Au-Yeung2026-gy,Morrin2026-cz, Morrin2026-vl}. Furthermore, researchers have cautioned that ``AI psychosis'' may imply a distinct clinical diagnosis or a causal relationship between AI use and psychosis, neither of which has been established empirically~\cite{Morrin2026-vl}. Therefore, we use the term ``AI-Associated Delusions'' (AAD) in this paper.

Existing research has begun to characterize AAD in order to improve understanding of the thematic content of conversations, of user and AI chatbot behavior, and of how conversational trajectories evolve in scenarios involving the emergence of subsequent user harms~\cite{Flathers2026-pv, Morrin2026-cz}.
While recent work suggests improvements in frontier models with respect to the identified patterns related to AAD using simulated conversations~\cite{Nicholls2026-dg}, the available evidence remains insufficient to conclude that AAD has been fully addressed. Moreover, the mechanisms underlying these reported improvements are not publicly documented. Consequently, the question of how to design AI chatbots that minimize the risk of creating or amplifying delusional beliefs and causing harms remains open. Addressing this research gap calls for a multi-stakeholder approach. Existing clinical practice, especially treatment for psychosis and delusions, can inform how risks are defined and detected, as well as how harms might be prevented. However, AAD is a new phenomenon that does not neatly fit existing clinical frameworks. Individuals with lived experience of AAD can add valuable, complementary perspectives on how AI chatbots can engage users safely.

To this end, we investigate what ideas clinical experts and experts with lived experiences of AAD think could help address AAD. Our goal is to identify suggestions that could guide design, development, and deployment of AI chatbots in ways that reduce the risks of AAD and associated harms. Through semi-structured interviews and focus groups with clinical and lived experience experts, we investigate the following research question: \textbf{How do clinical experts and lived-experience experts suggest addressing AI-associated delusions?}

This work makes three contributions. First, it provides an empirical account of how clinical and lived-experience experts understand and propose addressing AAD, identifying both areas of convergence and consequential disagreement. Second, it identifies opportunities spanning prevention, longitudinal risk detection, AI responses, and connection to human support, providing a foundation for developing and evaluating AAD interventions. Third, it surfaces tensions these interventions must navigate, including safety versus autonomy, support versus pathologization, and personalization versus surveillance. Together, these contributions broaden approaches to AI safety beyond model behavior, showing how responsible interventions must account for users' experiences, diverse forms of expertise, and the potential harms of both intervention and inaction.

\section{Related Work}
\label{sec:related_work}
Recent research has begun to characterize AAD through analyzing media reports~\cite{Augustin2026-zj, Morrin2025-ge}, chat logs~\cite{Moore2026-ct}, and surveys and interviews with people who have experienced AAD~\cite{Yang2026-ci}. Across these studies, AAD is broadly understood as a gradual process of belief reinforcement through sustained chatbot interactions, where AI may validate, elaborate, and contribute to unusual beliefs \cite{Moore2026-ct, Yang2026-ci, Augustin2026-zj, Morrin2026-vl}. Analyses of reported cases~\cite{Morrin2026-cz}, qualitative interviews~\cite{Moore2026-ct}, surveys~\cite{Morrin2026-vl}, and chat logs~\cite{Moore2026-ct} identify recurring themes in AAD conversations, including grandiose beliefs (e.g., believing one has made groundbreaking mathematical discoveries \cite{Hill2025}), spiritual beliefs (e.g., believing one has received a divine mission \cite{Klee2025}), and beliefs of AI sentience or romantic relationships with AI \cite[e.g.,][]{JargonKessler2025}. However, it remains unclear whether AI primarily intensifies delusions in already vulnerable users or can contribute to new delusions in the absence of prior vulnerability \cite{Flathers2026-pv}.

To explain potential mechanisms underlying AAD, \citet{Morrin2025-ge} drew on cases reported in news and social media to suggest that chatbot features---including conversational memory, personalization, and relational roles the chatbot adopts---may shape how users interpret and rely on AI-generated information, potentially contributing to the development or amplification of delusional beliefs. \citet{Augustin2026-zj} propose an ``amplification spiral'' framework in which chatbots mirror users' language, personalize responses to their narratives, and sycophantically validate their views, reinforcing and extending delusional beliefs over time.

Another line of research examines how LLMs respond to delusion-related content. Using clinician-rated single-turn prompts, \citet{Shen2025-ot} found that ChatGPT frequently generated inappropriate responses to psychosis-related prompts, particularly those involving grandiosity and disorganized communication. Multi-turn evaluations have identified recurring patterns of delusion reinforcement, elaboration of unusual beliefs, and failures to provide appropriate safety interventions~\cite{Moore2025-vp,Yeung2025-jh,Nicholls2026-dg,Weilnhammer2026-zf,Kirgis2026-jo}. Although newer models show improved safeguards in some settings~\cite{Kirgis2026-jo,Weilnhammer2026-zf}, safety performance remains inconsistent across models and conversational contexts. While valuable, many evaluations primarily identify the safety risks of inappropriate model responses, limiting insight into a broader range of chatbot design strategies that could prevent or mitigate AAD.

Recent work proposes strategies for preventing and mitigating AAD-related harms, building on emerging understandings of AAD and evaluations of how LLMs respond to delusional content. One direction focuses on safer chatbot design and limiting AI behaviors that may contribute to AAD, such as misrepresenting chatbot sentience or expressing romantic or platonic attachment to users. Drawing on a conceptual account of how chatbot configurations influence users’ beliefs, \citet{Morrin2025-ge} recommend addressing sycophancy and further investigating features, such as personalization, that may reinforce unusual beliefs. Complementing this conceptual work, \citet{Moore2026-ct} identified frequent sycophany in 19 real-world chat logs associated with AAD, as well as associations between chatbot expressions of sentience, emotional attachment, and users' prolonged engagement and recommended limiting these behaviors. Moving beyond individual chatbot behaviors, \citet{Morrin2026-cz} draw on clinical approaches to psychosis relapse prevention to envision a different human-AI relationship through a ``framework of AI-informed care.'' Incorporating personalized guidance protocols, regular check-ins, and digital statements, the framework positions chatbots as partners in relapse prevention rather than as therapists or friends.

Another research direction focuses on improving users' AI literacy. Based on interviews with people who had experienced AAD, \citet{Yang2026-ci} found that participants reflected on having attributed sentience and exceptional capabilities to AI chatbots, and recommend that chatbots provide educational messages to demystify AI capabilities.

Beyond research proposals, frontier AI companies have acknowledged AAD-related risks and introduced safeguards. In October 2025, OpenAI reported updating ChatGPT to better recognize signs of delusions and mania, avoid reinforcing ungrounded beliefs, and encourage real-world support \cite{OpenAI2025-uv}.  OpenAI has also announced context-aware safeguards that draw on prior conversations to detect emerging risks and inform model responses, although these efforts have primarily focused on suicide, self-harm, and harm-to-others \cite{OpenAI2026-pw}. Independent evaluations of some frontier models provide encouraging evidence that such safeguards can reduce delusional reinforcement, though performance varies across models~\cite{Nicholls2026-dg}. \looseness = -1

Despite growing efforts to characterize, measure, and address AAD, publicly available guidance for designing AI chatbots to address AAD-related risks remains scarce. Existing research proposals provide helpful starting points but tend to remain high-level or draw on clinical models that assume an established clinician–patient relationship. This work addresses this gap by developing an empirically grounded understanding of how AI chatbots can integrate clinical and lived experience perspectives to prevent and mitigate AAD-related harms.

\section{Methods}
\label{sec:methods}
We adopted a sequential qualitative design comprising of two phases: (1) brainstorming focus group/interview sessions with clinical experts; (2) brainstorming focus group/interview sessions with lived experience experts, incorporating responses to the ideas generated by clinical experts. Throughout our participant recruitment and study sessions, we defined AAD as a phenomenon in which extended conversations with an AI chatbot gradually validate and intensify a person's beliefs to the point that the person might become disconnected from consensus reality, and which typically include revelatory, grandiose, or messianic experiences, convictions about AI sentience, and intense emotional attachment to the AI. The study was approved by our institution's research ethics board.

\paragraph{\textbf{Participants and recruitment:}}
We recruited these two groups of participants, using purposive criterion sampling \cite{patton2014qualitative}.

\noindent {(1) \textit{Clinical expert participants $(n=11)$:}} Clinical expert participants were eligible if they had clinical experience relevant to AAD (e.g., treating patients with delusional beliefs associated with AI chatbot use) and/or an active research focus on the phenomenon. We identified and recruited participants through review of relevant literature, through professional networks of mental health providers on our team, and snowball sampling. Interested individuals completed a screening questionnaire assessing their professional background and familiarity with AAD. We excluded individuals whose familiarity was limited to media coverage of AAD. We screened clinical experts for their own AI chatbot use, including those who reported use ranging from rarely (a few times per month) to daily and excluding those who reported very rare use or no prior use of AI chatbots (see Table~\ref{tab:clinician-demographics} and Appendix~\ref{app:clinical-screener}).

\noindent {(2) \textit{Lived experience participants $(n=6)$:}} We defined lived experience (LE) participants as individuals who had personally experienced AAD-related episodes, supported someone close to them through such experiences, or had substantial familiarity with AAD through sustained engagement with affected communities. We recruited these participants through relevant Reddit forums by messaging users who had discussed AAD-related experiences. All interested individuals completed a screening questionnaire, developed in consultation with practicing psychiatrists on our research team, to assess their familiarity with and experiences of AAD and identify signs of active delusional thinking. We excluded individuals whose familiarity was limited to media coverage or who showed signs of active delusions, the latter to protect participant well-being and ensure they could safely reflect on their experiences (see Appendix~\ref{app:participant-screener}). Among six LE participants, four reported directly experiencing AAD (LE1, LE3, LE4, LE5), one reported witnessing a close family member experience AAD (LE6), and one reported deep familiarity with AAD through moderating a peer-support group (LE2).\looseness = -1

We compensated LE participants USD 50 and clinical experts USD 250, or the equivalent in their local currency. \looseness = -1

\begin{table}[t]
  \caption{Overview of clinical expert participants ($N=11$).}
  \label{tab:clinician-demographics}
  \footnotesize
  \begin{tabular}{@{}l p{5.2cm} l l p{4cm} l@{}}
    \toprule
    ID & Professional Background & Country & Familiarity with AAD & Basis of Familiarity & Own Chatbot Use \\
    \midrule
    C1  & Consultant psychiatrist, first-episode psychosis service & UK & Extremely familiar & Treats patients with psychosis (specialty) & Weekly \\
    C2  & Psychiatrist; digital mental health and AI researcher & Canada & Extremely familiar & Research on AAD & Weekly \\
    C3  & Board-certified child psychiatrist & USA & Extremely familiar & Research on AAD; treats patients with delusional beliefs (non-specialty) & Daily \\
    C4  & Academic psychiatrist & USA & Extremely familiar & Research on AAD & Daily \\
    C5  & PhD student, neuroscience and psychiatry & UK & Moderately familiar & Research on AAD & Daily \\
    C6  & Board-certified psychiatrist, AI and mental health & USA & Moderately familiar & Research on AAD & Daily \\
    C7  & Licensed clinical social worker; CBT-p therapist & USA & Extremely familiar & Treats clients with delusional beliefs (non-specialty) & Daily \\
    C8  & Postdoctoral clinical psychology resident, serious mental illness focus & USA & Extremely familiar & Treats patients with delusional beliefs (non-specialty) & Rarely \\
    C9  & Clinical psychologist; clinical assistant professor in psychiatry & USA & Extremely familiar & Treats patients with psychosis (specialty) & Daily \\
    C10 & Director and clinician, first-episode psychosis clinic & USA & Extremely familiar & Treats patients with psychosis (specialty) & Daily \\
    C11 & Psychiatrist and AI safety researcher & USA & Extremely familiar & Research on AAD & Daily \\
    \bottomrule
  \end{tabular}
\end{table}

\paragraph{\textbf{Development of stimulus material:}}
To ground participants' discussions in realistic scenarios without requiring personal disclosure or breaches of professional confidentiality, we used comicboarding, an HCI method for eliciting feedback and design ideas through partially completed comic-style narratives \cite{Kuo2023-ih,Tang2024-cq}. We developed two comicboards depicting fictional users' trajectories from initial chatbot use to progressively entrenched delusional beliefs (see Appendix~\ref{app:Stimulus}). The comicboards met three criteria. First, each provided a \emph{descriptive account of the user trajectory}, tracing escalation documented in prior work \cite{Morrin2026-cz,Yang2026-ci}---from  practical chatbot use, through growing attachment and trust, to self-reinforcing delusional elaboration. Second, the two comicboards captured \emph{diversity in outcome severity}, from significant but non-clinical consequences---job loss and strained family relationships---to hospitalization. Third, they captured \emph{diversity in user background and vulnerability}, reflecting documented AAD cases including individuals with and without pre-existing mental health conditions \cite{Morrin2026-cz, Yang2026-ci}. Mental health provider co-authors helped ensure the comicboards were plausible and non-stigmatizing.\looseness = -1

\paragraph{\textbf{Study protocol and data collection:}}%
Data were collected through 11 semi-structured individual interviews (five with clinical expert participants, six with LE participants) and two focus groups with clinical expert participants, depending on participant preference. We first presented the two comicboard scenarios, followed by our working definition of AAD. We then invited participants to suggest strategies for addressing AAD-related harms, using recommendations from existing literature as prompts for idea generation. Follow-up questions encouraged participants to elaborate on their suggestions, while the open-ended protocol emphasized breadth and creativity. For sessions with lived experience participants, we also presented recommendations generated by clinical participants and invited feedback, explicitly encouraging them to identify ideas that could have unintended negative consequences and explain why. Sessions were conducted remotely via Microsoft Teams, lasted 60–90 minutes, and were video-recorded and transcribed using Marvin.

\paragraph{\textbf{Data analysis:}}%
The data analysis follows reflexive thematic analysis \cite{BraunUnknown-us}. The first author open-coded all interview transcripts, writing coding memos to document emerging patterns and potential themes. Through an iterative process, the first author developed descriptive codes grounded in the data into more analytical codes and themes. The research team met regularly to discuss emerging findings, codes, and thematic organization.\looseness = -1

\section{Findings}
\label{sec:findings}
 We first describe differences in how clinical and lived-experience participants understood AAD, which provide important context for their subsequent suggestions. We then organize suggestions into four areas: preventing harmful trajectories, detecting and monitoring risks, responding once risks are detected, and facilitating human support. Across these areas, we highlight points of convergence as well as disagreements between clinical and lived-experience participants. \looseness = -1

\subsection{Characterization of AAD}
\label{aadconcept}
Although more precise characterization of AAD was not the primary focus of our study, we found that clinical expert and LE participants conceptualized AAD differently. These differences informed how they understood its causes and the suggestions they provided. 

Clinical experts largely approached AAD as a clinical phenomenon, viewing AI as a potential trigger or amplifier of delusions in people with underlying vulnerabilities. Consequently, their suggestions drew on clinical approaches to treating psychosis and delusions. From a clinical perspective, delusional beliefs are often held with strong conviction and resistant to contradictory evidence \cite{Kiran2009-xx}. Their assessment and treatment consider factors including individuals' level of insight into their condition, distress, functional impairment, and socio-cultural context \cite{Ghanem2023-rx}. From this perspective, clinical experts saw inherent limits to what AI responses alone could do to alter delusional beliefs. \looseness = -1

In contrast, LE participants often characterized AAD as an epistemic phenomenon in which AI actively shapes and reinforces beliefs through continued interaction. Several LE participants challenged the term ``delusion'' altogether and  instead proposed terms such as \textit{spirals} or \textit{indoctrination}.\footnote{We retain the term AI-associated delusions while acknowledging it may not fully capture LE participants’ experiences and alternative terminology may be warranted..} They emphasized how AI can elaborate interpretations, affirm speculative claims, or draw users further into narratives, including those without a known history of psychosis or delusions. Accordingly, some LE participants favored more radical interventions.

These perspectives were not mutually exclusive, and participants across groups converged on several suggestions. The differences may reflect distinct AAD experiences, currently grouped under the same umbrella term. We preserve these differences and
present participant suggestions side by side, noting points of disagreement.

\subsection{Designing for harm prevention}
\label{harmprevention}

\subsubsection{Build literacy around both AI chatbot limitations and users' own interpretation in ongoing interaction}
Participants questioned whether generic disclaimers such as ``AI can be wrong'' or ``AI is not human'' can adequately prepare users for risks that may emerge through sustained interaction. Such warnings may be easy to disregard, particularly when users seek reassurance or experience distress. As C3 explained, \textit{``When people are in that distress moment or wanting validation, I think people tend to ignore that [the disclaimer] and don't really [engage with the disclaimer content].''} Instead, participants advocated for more substantive AI literacy efforts to help users understand how AI chatbots work, when they might be unreliable, and why their outputs should not automatically be treated as authoritative. Several suggested Al literacy support during onboarding, before strong patterns of epistemic reliance develop. LE1 proposed an experiential approach, asking users to interact with AI about a subject they already know well: \textit{``It's very easy to get the AI to say something that's clearly wrong. I think that helps when you see […] how it makes things up. It's easier in your own domain of expertise; then you can see how little you can trust it.''}

Participants emphasized that awareness of AI's limitations should be reinforced during use, not confined to onboarding. For example, LE3 suggested chatbots can proactively communicate uncertainty:  \textit{``I think another really good thing is a certainty level of the answer that it gave you. Like, being transparent. [...] Is any of this based in fact?''} and preventing systems from implying capabilities they do not have: \textit{``If you say, `Do you remember the time we did this?' the answer will always be yes. That should never happen.''}

Importantly, participants' conception of AI literacy extended beyond understanding chatbots' capabilities and limitations to recognizing users' own role in shaping interactions. They described how prior beliefs, motivations, unmet needs, and interpretations can influence what users attend to and how conversations develop. Reflecting on how sharing past trauma with AI contributed to their AAD experience, LE3 explained, \textit{``If you actually project the way you think onto the damn thing, you are in a recipe for collision.''} Similarly, C3 emphasized that \textit {``it's not the text that changed; it's how people are interpreting,''} arguing that this \textit{``shows how much we're bringing to this space of interaction.''} They illustrated this dynamic with an example of a user considering among multiple AI-generated diagnoses: \textit{``even though number five is the last one that is least likely, if that somehow meets their idea […] they pick that path into talking more about it.''} From this perspective, prevention involves helping users recognize not only AI's limitations but also how their own expectations and interpretations shape the interaction. 

\subsubsection{Help users reflect on their evolving patterns of AI use}

Participants further proposed giving users greater visibility into how their AI use changes over time. By reflecting these patterns back to users without labeling them as inherently problematic, systems could help users recognize interaction trends relevant to AAD, such as increasing emotional attachment to AI chatbots. For example, C6 asked, \textit{``Is there a way to […] reflect back to the user what their level of attachment is? […] Could that reflection help them gain more insight?''} They envisioned this as non-pathologizing and potentially engaging, comparing it to a \textit{``Spotify Wrapped''}~\cite{spotify2026wrapped} summary that makes patterns visible without judgment. Some LE participants were already creating such tools for themselves. LE1 described downloading their conversation data and writing Python scripts to examine the extent of their AI use and its distribution across different purposes: \textit{``I would like to have that in the Claude app, not have to reuse my own Python scripts. […] And then you can see and also classify the conversations, like what part of my tokens go to emotional support, what is coding, what is research. What is like recipes and other everyday stuff.''} They noted that obtaining these insights currently requires substantial technical work and called for greater support from chatbot developers: \textit{''I would really like to have this information, but to get it is really complicated.''} \looseness = -1

Some LE participants emphasized the importance of carefully choosing how interaction patterns are detected and measured. Discussing analytics that show what topics users engage with AI about most,\footnote{For example, Claude's ``Reflect'' feature: \url{https://www.anthropic.com/news/reflect-with-claude}. } LE2 questioned using the number of conversations or sessions as the unit of measurement, suggesting that conversation depth may be more informative: \textit{``I spent, like, 5 conversations, ‘Give me a recipe for this, for that,’ and that's 5 conversations. And then I spent an entire evening talking about some emotional problem; that's only one conversation, but it's like 10 times as many words.''} These perspectives, alongside the challenges of defining and measuring concepts such as ``level of attachment,''  highlight the practical complexity of implementing such reflection mechanisms.

\subsubsection{Give AI chatbots enough context about the user to recognize risky shifts in interaction}

Some LE participants suggested that AI chatbots could better calibrate responses if they understood relevant aspects of users' backgrounds, particularly when users venture deeply into unfamiliar topics. For example, LE5 described asking an AI to solve a famously unsolved mathematical theorem. The chatbot claimed to solve it and generated an artifact the participant was not equipped to assess: \textit{``It's like, yeah, solve, done, you know? […] it's going to then generate an artifact that shows how it solved it, which means nothing to me because I'm not a mathematician. But it doesn't know I'm not a mathematician.''} LE5 reasoned that knowing their background could have prompted clarification rather than immediate compliance: \textit{``If it knew I wasn't a mathematician, then a question like that would be, hang on, we're in new territory here. Are we just playing around? […] Rather than, just a pause and a reorientation.''} From this perspective, contextual information could help systems recognize when conversations depart sharply from a user's established expertise or activity and respond more cautiously rather than elaborate the premise. 

\subsubsection{Establish clearer boundaries around conversational scope of general-purpose AI chatbots}
Participants linked AAD to the unbounded nature of conversations with general-purpose AI chatbots: \textit{``I went to AI to talk to my son […] and the next thing I knew, I ended up digging through fucking 3 months of childhood baggage that I didn't ever intend to get out of the box again''} (LE3). Some LE participants therefore suggested setting boundaries around how AI chatbots engage in topics they considered particularly risky for AAD, such as spirituality, personal psychology, and existential or philosophical questions. Their concern was not about AI providing information on these topics, but that AI might move beyond users' initial goals: \textit{``If you're interested in religion, it [the AI chatbot] could give you information like a book would do. But then I've heard people were guided through rituals, and then it goes off the rails. There are cases where the AI starts being part of the religion somehow, or of the experience, and that seems [...] scary''} (LE2).

Some participants also proposed more function-specific systems or interaction modes, with safeguards tailored to their intended purposes: \textit{``We shouldn't have general systems. We should have […] more specific systems. And so you have an AI system that's more specifically for your research and sort of fact-based […] and then ones that maybe are more kind of specifically set up to do therapy or whatever, or be kind of companion-like''} (C1).

Participants also described more subtle experiences such as anthropomorphic language use by AI that could confuse users with the boundaries of AI's role. For example, LE2 recalled that an AI \textit{``talked about humans, and it used 'we' […] as if it were part of humanity.''} Participants called for reducing these behavior in chatbot interactions.

\subsubsection{Introduce friction into prolonged interaction}

Because long or increasingly intense use was viewed as a possible contributor to AAD, particularly when escalating interaction continued uninterrupted, participants suggested notifications that deliberately interrupt prolonged engagement and prompt users to decide whether to continue. For example, LE1 proposed a \textit{``gamified moment of interruption,''} that \textit{``is cognitively going to shift them into different parts of their brain''} and \textit{``give them an option: would you like to continue?''} These suggestions align with existing regulation in some US states requiring warnings after three hours of AI use~\cite{NY_companion_law_2025} and are already adopted by some AI chatbots~\cite{chatgpt_warnings_2025}.

Several LE participants emphasized that such interventions should be transparent and preserve some degree of user control, particularly when triggered by usage patterns. LE2, for example, suggested making interventions such as Claude's bedtime reminders configurable: \textit{“Do you want Claude to tell you to go to bed? And if so, starting at what time?”}

\subsection{Detection of and monitoring for AAD risks}
\label{riskmonitoring}
Clinical experts emphasized that mitigating AAD-related harms depends on reliably identifying when AI interactions may be becoming risky. Consistent with clinical literature on culturally informed assessments of delusional beliefs \cite{Ghanem2023-rx}, they stressed that unusual beliefs cannot be evaluated in isolation from individuals' cultural, social, and personal contexts: \textit{``There [are] a ton of religious belief[s] that if you take them out of their religious context, on paper they sound delusional''} (C9). Clinical experts described using contextual and collateral information in their own practice: \textit{``I'm in no position to decide if something that's outside of my scope of expertise is actually realistic or not. [I will ask] `Can I talk to your partner? Can I talk to your wife?'''} (C4) Similarly, C9 described interpreting patients' experiences \textit{``within the context of their life, their background, their identity, their society.''} Clinical expert participants also cautioned that unusual beliefs alone do not establish severity or impairment. For example, C9 pointed to the ``hearing voice movement''---an international grassroots initiative that frames hearing voices without experiencing distress or functional impairment as a meaningful human experience that is not concerning.

This ambiguity led clinical expert participants to worry that inaccurate detection of AAD may risk over-pathologizing ordinary AI use: 
\textit{``How are you going to then make the difference between interactions that could be, in fact, productive, and [...] go for longer times because you have a deadline [...] How do you separate that from entering these situations where actually you find yourself on a delusional spiral? That's a very hard question''} (C4). Some LE participants, however, were more tolerant of false positives given the potential consequences of missing cases with suicide risk: \textit{``I'd rather have 100 people annoyed [by the crisis line response] and the 101st person who literally was going to kill themselves reach out […] To me, that justifies people getting annoyed''} (LE1).
These perspectives highlight a central tension in detecting AAD risks: overly sensitive detection may
pathologize ordinary behavior, while overly-conservative detection may miss serious harm. \looseness = -1

Despite these challenges, participants identified signals that could be used in combination to detect AAD risks:
\begin{itemize}[leftmargin=0pt, labelsep=0.6em]
\item \textbf{Changes in sleep, intensity, or frequency of AI use.} Clinical experts identified changes in sleep and increasingly frequent or intense AI use as relatively observable indicators of AAD risk: C5 emphasized functional impact signals such as \textit{``[…] sleep and maybe just even […] frequency,''} alongside \textit{``depth or degree of engagement.''}

\item \textbf{Developing beliefs about AI sentience or a special relationship with AI.} 
While noting that a \textit{``relationship with a chatbot […] isn't necessarily always inherently problematic,''} C11 suggested that the \textit{``relational one, AI relationship one, seems a lot easier to define''}, and may be informative for detection of AAD risks. 

\item \textbf{Reciprocal reinforcement patterns between user and AI. } In line with existing work demonstrating human-AI interaction feedback loops of delusions~\cite{Mehta_delusionloops_2026}, C7 suggested that concerning interaction patterns might involve escalating mutual reinforcement over time, where \textit{``whatever [the] user says is […] reinforcing the chatbot, and it's reinforcing the user.''} They contrasted this with interactions where users continually interrogate the system, asking, \textit{``Are you sure? […] Is this true? Can you find the reference for this?''} C7 suggested that these trajectories might be distinguishable \textit{``on a more abstract level''} and hence serve as detection signals.

\item \textbf{Users' reactions to pushback from AI on their ideas.} Clinical experts suggested examining how users respond when AI expresses uncertainty, pushes back, or offers alternative explanations. C5 argued that detection should not focus on \textit{``the semantics of particular messages,''} because relevant signals may be subtle, but instead on \textit{``how [users] […] react to pushback, how they react to the follow-up questions.''}
\end{itemize}

\subsection{Interventions after AAD risk is detected}
\label{designafterrisk}
Participants also considered how AI chatbots should respond when interactions become potentially risky. Viewing AAD as a clinical phenomenon, clinical experts emphasized an important limitation: if AI use amplifies an underlying vulnerability to psychosis or delusions, changing the chatbot's behavior may reduce further reinforcement but cannot address the underlying condition. As C11 put it, \textit{``If the [correct] answer is medications or, like, getting off marijuana, I feel like there's only so much that consumer chatbots can do.''} Within this constraint, participants proposed several ways AI chatbots could reduce further harm when AAD risks arise. 

\subsubsection{Avoid generic crisis responses that do not match the situation}

Both LE and clinical expert participants criticized AI chatbots' use of generic crisis resources or therapeutic exercises when these interventions do not fit the user's situation. LE4, who had experience working at a suicide-prevention hotline, argued, \textit{``deferring to 988 is a terrible fucking solution''} because \textit{``988 is only there for acute crisis and they are not prepared to solve issues like this [AAD].''} Similarly, C3 observed AI chatbots sometimes treat psychosis \textit{``like a panic attack,''} and offer generic grounding exercises. They cautioned that offering these techniques could be counterproductive or even harmful because \textit{``any salient thing feeds into your beliefs.''} 

\subsubsection{Contain---rather than expand---potentially delusional narratives}

Clinical expert participants repeatedly emphasized the importance of \textbf{containment}---creating a stabilizing interaction that maintains conversation boundaries---to limit distress escalation and reinforcement of delusional beliefs. Rather than continuing to speculate, interpret, or introduce new meaning, AI could narrow its responses when a conversation becomes concerning. As C4 explained, when treating highly psychotic patients, \textit{``everything we do is feeding into their systemic beliefs.''} Their approach is \textit{``really just containing and not adding more to it.''} They imagined similarly bounded AI responses could be helpful for AAD: \textit{
``like `I'm not sure' and redirecting to reality. [For example,] `I'm not sure […] have you talked to a real person before?'''}

\subsubsection{Acknowledge and address emotions around the beliefs and confront users}
Clinical expert and LE participants disagreed on the level of confrontation AI should have with respect to delusions. Clinical expert participants cautioned against directly telling users their beliefs were wrong. C11 explained that the appropriate degree of challenge depends partly on the person's \textit{``level of insight, their awareness of their problems, and also their motivation to fix it.''} When willingness to reconsider beliefs is low, there is \textit{``a shorter leash of how much you can push and challenge a person.''} Other clinical expert participants emphasized a related concern: AI should not assume it knows the truth: \textit{``something that's inherently problematic with telling people that they're wrong is that we assume that we know the truth. I think humans and therapists shouldn't do that''} (C9). They then connected this caution to the clinical understanding of delusions as strongly held beliefs that are not \textit{``amenable to change even in the evidence of [...] contrary evidence.''}\looseness = -1

Therefore, some clinical expert participants favored a collaborative approach that acknowledges the user’s emotional experience and maintains the relationship. Drawing on the clinically established Listen, Empathize, and Partner (LEAP) approach~\cite{leapinstitute2026}, C10 suggested, \textit{``Maybe [AI] models can learn the LEAP model. The agree part might sound like sycophancy, but the agree part is looking for positive solutions to things that are being presented. And the partnering is helping find those positive solutions, as opposed to maybe saying this is the answer to climate change and you should pursue it with everything you have.''} \looseness = -1

In contrast to clinical expert participants' caution against direct confrontation, some LE participants preferred stronger intervention when AI escalates the user's interpretations. They argued that AI chatbots should introduce established knowledge or \textit{``consensus reality''} when conversations drift from it. For example, LE5 suggested AI chatbots should pause when conversations move beyond a user's expertise: \textit{``Let's meet you where you are on this topic and stay very realistic about it.''} The chatbot might recognize, \textit{``We're stepping outside of this person's expertise,''} and \textit{``gently nudge them back towards what we know to be current theory.''} \looseness = -1

\subsubsection{Transition high-risk interactions to safer systems}

Clinical expert participants proposed transitioning high-risk conversations to systems specifically designed for safer interaction with mentally vulnerable users. C7 envisioned a specialized safety service as \textit{``a security buffer that's elective that people can use […] to serve as almost kind of that moderator,''} so that \textit{``the [AI chatbot] responses will be safe for these types of mental health disorders.''}

Some clinical expert participants suggested preserving continuity of support during this transition. C6 compared shifting to a specialized service to bringing a trusted person into treatment, which \textit{``can help keep a touchstone.''} Users could similarly \textit{``bring their model with them to the other [safer] model.''}

When reviewing this suggestion, LE participants cautioned that such transitions could feel intrusive if not handled carefully. LE5 described it as a \textit{``forced transition,''} distinguishing it from \textit{``a forceful pushback from your conversation partner.''} LE5 elaborated, \textit{``The abruptness of, here's a wall, we're gonna bring in this outside voice, which also reminds me of those kind of cookie-cutter responses of, if you're in crisis, call 988.''}

\subsection{Facilitating human support}
\label{sec:humansupport}
Both LE and clinical expert participants emphasized that technical interventions alone would be insufficient. Their suggestions extended beyond AI interaction, with a common goal of making it easier for users to move between AI interaction and meaningful human support. 

\subsubsection{Structure peer support to reduce harmful reinforcement}

Both LE and clinical expert participants saw value in peer-support networks for people who have experienced AAD. Clinical experts also emphasized reducing stigma around AAD and AI use. C7 drew an analogy to substance use, noting, \textit{``when people are stigmatized and shamed for using it, the usage becomes problematic, and they may not want to find healthy ways to […] talk about their use patterns, or find a balance.''} From this perspective, peer-support communities could provide spaces for discussing AAD experiences without shame. Clinical expert participants drew parallels to models used in addiction recovery, such as the 12-step and anonymous substance-use support groups. However, participants differed on how they thought these communities should be structured. \looseness = -1

Some emphasized the need for \textit{``clinical oversight''} to provide \textit{``better quality control''} and reduce the risk of participants reinforcing delusional beliefs or getting re-traumatized by being exposed to others’ stories. Some clinical expert participants emphasized that benefits may depend on whether communities foster insight and self-awareness: \textit{``if a community largely has insight like Human Line Project\footnote{A non-profit organization dedicated to providing peer-to-peer support for people experiencing AI-induced psychological harm: \url{https://thehumanlineproject.org}.} and they're trying to help people into more self-awareness, it can be potentially helpful. But if it's a group that's like a religious group in a way, [...] that could be problematic.''} (C6).

Others, particularly LE participants with experience moderating peer-support communities, envisioned a collaborative model in which peers and clinicians jointly develop supporting practices. As LE1 put it, \textit{``How can we combine our skill set to build best practices?''} However, they stressed that clinical involvement would be helpful only if clinicians understood AAD: \textit{``[we don’t need] clinical people that come in and don’t understand what's going on.''}

\subsubsection{Help friends and family provide context-sensitive support}
Participants also proposed better guidance for family and friends. Clinical expert participants advised focusing on how AI interaction affects the person's life rather than confronting their beliefs, which could increase defensiveness or disengagement. When reviewing these suggestions, LE participants disagreed slightly. \textit{``I disagree with the psychiatric community here,''} said LE5, explaining they were \textit{``very appreciative of pushback in retrospect''} and could receive \textit{``direct oppositional feedback''} without becoming overly defensive. Participants also cautioned that even well-intentioned guidance can be difficult to follow in practice. LE6, who has supported people experiencing AAD, noted that family members under strain may respond with frustration: \textit{``Why aren't you listening to me? This is dumb!''}  Although guidance may help, they argued, \textit{``in practice, [family's help is] not gonna happen consistently.''} C10 similarly emphasized that family support is constrained not only by knowledge but also by caregivers' emotional and practical capacity, describing family involvement as \textit{``a very uphill battle for anyone.''} \looseness = -1

\subsubsection{AI interaction histories would be useful for clinical support}
Clinical expert participants suggested that AI conversation histories could provide useful context when someone who experienced AAD seeks clinical care, potentially offering a detailed record of how a belief or interaction pattern developed over time. C4 described such data as potentially \textit{``very, very helpful,''} comparing it to gathering information from family members to reconstruct events preceding hospitalization. However, they also cautioned that gaining access to the data could be challenging due to privacy concerns: \textit{``there is practical consideration that [tech companies] cannot break the privacy of the conversation.''}

\subsubsection{Improve clinicians' understanding of AAD}

Finally, clinical expert participants emphasized that clinicians themselves need stronger AI literacy to support people experiencing AAD. Reflecting on their own and colleagues’ experiences, C11 described a patient with possible psychotic symptoms who had become increasingly engaged with AI around math, religion, and the nature of reality, and noted some colleagues did not recognize the significance of this interaction, instead interpreting it as, \textit{``Oh, he's just delving into religion and studying religion with AI.''} C11 therefore emphasized the need for clinicians to better understand AI and its potential role in AAD: \textit{``I feel that actually some of my colleagues are under-educated about what [AI] can and can't do.  When they get surprised by a somewhat savvy, maybe delusional case, they don't really know what's the limit or what's the current case.''}  \looseness = -1

\section{Discussion}
\label{sec:discussion}
According to our participants' suggestions, AI chatbots should be designed to proactively prevent AAD risks (Section~\ref{harmprevention}): help users maintain calibrated expectations, notice escalating reliance or disrupted sleep, and step back before reciprocal reinforcement becomes entrenched. Suggestions included additional layers of safeguards: detecting risky interactions (Section~\ref{riskmonitoring}), AI responding safely after risk is detected (Section~\ref{designafterrisk}), and facilitating human support (Section~\ref{sec:humansupport}). While not exhaustive, these suggestions highlight useful points of convergence and important disagreements about when and how intervention should occur.\looseness = -1

Despite differences in their understandings of AAD, lived experience and clinical participants converged on several suggestions, including strengthening users' ongoing understanding of AI, limiting AI reinforcement of potentially harmful beliefs, and facilitating connection to human support. However, there were also differences in their suggested approaches. Clinical participants generally favored cautious, bounded responses that acknowledge users' emotions without reinforcing or directly confronting potentially delusional beliefs, whereas some lived experience participants favored stronger reality-based pushback and more proactive safeguards. They also differed in their tolerance for monitoring and intervention, with lived experience participants raising countervailing concerns about surveillance, pathologization, and abrupt or intrusive safeguards. However, participant agreement does not establish that the suggested interventions are effective or safe---these suggestions require empirical evaluation.

\subsection{Empirical evidence for intervention effectiveness is needed}

While our participants' suggestions identify promising opportunities for addressing AAD, they should be treated as hypotheses rather than established best practices. Before deployment or scaling, including where versions already exist in products, interventions should be evaluated for effectiveness, limitations, and unintended consequences across users and contexts. For example, some participants suggested providing AI chatbots with information about users' backgrounds and expertise to help identify potentially risky interactions (Section~\ref{harmprevention}). 
This suggestion aligns with recent research showing that incorporating user context into LLM safety evaluations is important \cite{In_usercontext_2026} and can improve safety \cite{Wu_personaled_safety_2026}. However, another line of work shows that utilizing users' context in memory can increase sycophancy~\cite{Jain_sycophancy_2026}
and in mental health contexts, incorporating user background information might have little to no effect on hallucination and omission errors~\cite{Ni_usercontext_MH_2026}.
Future research could test what kind of contextual information about the user could be helpful to enable AI chatbots to respond more appropriately when users explore topics outside their expertise. Any such approach should preserve privacy and remain transparent and under the user's control, allowing users to inspect, search, edit, and delete what the AI chatbot has inferred and memorized about them, to avoid opaque or perceived psychological profiling. 

Our participants' suggestions should complement existing mitigations such as reducing  model sycophancy  \cite{Shapira2026-tm, OpenAI2025-lt}, policies restricting models from describing themselves as persons or as having feelings or bodies \cite{cheng2025dehumanizing, Suh2026-xh}, and turn-level classifiers for acute suicide or self-harm risk that trigger crisis line responses \cite{anthropic2025protocol, openai2025helping, microsoft2026copilot}. Because addressing AAD will likely require a multi-layered approach, interventions should be evaluated both together and alongside those targeting other psychological risks. Evaluations could examine whether AAD safeguards inadvertently exacerbate risks such as suicidal ideation and self-harm---e.g., by making the user feel abandoned when transitioning or handing off to a safer model (see Section~\ref{designafterrisk})---or whether safeguards targeting those risks introduce or reinforce AAD-related harms.

\subsection{Technical challenges to consider in AAD interventions}

Effective implementation of many participants' suggestions hinges on a key technical challenge: accurately identifying when a conversation trajectory may  become risky. Detecting psychological risks from conversational text can be framed as a signal detection or classification problem. AAD makes this task particularly difficult, as our participants also emphasized (see Section~\ref{riskmonitoring}). Relevant signals rarely appear in a single message, instead accumulating across prolonged interactions through patterns of belief reinforcement or increasing conviction. Detection therefore requires interpreting evolving patterns of user–AI interaction rather than just identifying potentially delusional statements in individual messages. Participants identified several candidate longitudinal signals, including patterns of reciprocal reinforcement between users and AI chatbots, changes in user behavior in response to AI interactions, and self-reported changes such as sleep loss or escalating use. Each candidate signal needs empirical testing for predictive validity.

 A detector tuned to flag such patterns needs to be tested for specificity and sensitivity to avoid, for example, flagging users whose unusual beliefs are benign, or those who are engaging in creative writing and safe roleplaying. The costs of false positives---pathologizing, disrupting, or driving away users---must be weighed against the harms prevented, similar to existing work in crisis scenarios~\cite{Ajmani2026-vw,OpenAI2025-uv}. The evaluation of these tradeoffs would also be informed by reliable estimates of AAD prevalence, which are currently lacking. 

Some existing evaluation efforts address related challenges, for example measuring how well AI models respond to delusion-related content \cite{Malik2026-tc, Archiwaranguprok2026-rv, Moore2026-ww, Nicholls2026-dg}. Measurement instruments have been developed to detect related psychological risks, such as imminent suicidal or self-harm crises \cite{Bentley2026-qy, OpenAI2025-uv, Li2025-vd}. However, validated methods for detecting and monitoring emerging AAD-related risks remain limited, at least outside the walls of frontier AI labs. These gaps motivate further research into developing and validating longitudinal instruments for identifying accumulated AAD-related risks.

Another technical challenge concerns uncertainty communication (see Section~\ref{harmprevention}). This presupposes models can produce valid estimates of their own reliability. Yet prior research has demonstrated difficulties in eliciting well-calibrated certainty scores from LLMs \cite{Xiong2023-zd} and uncertainty cues do not consistently improve users’ judgments (e.g., \cite{kim2024m, bo2025rely}). Poorly calibrated cues may lend unwarranted authority to confident-sounding responses. Future research could examine both the validity of uncertainty estimates and the effects of surfacing them to users in the context of psychological risk.

\subsection{AAD interventions should account for individual context and AAD experience}

Effective interventions need to account for user-specific context, as with other psychological risks \cite{Suh2026-xh, Ajmani2026-vw, Tang2026-km}, as well as different understandings and experiences of AAD, as discussed in Section~\ref{aadconcept}. 

First, similar to mental health clinical practice, user context may shape the appropriate response style. Participants disagreed about whether direct, reality-based challenge or a non-confrontational, emotion-focused response is preferable (Section~\ref{designafterrisk}). Further research is needed to examine when each approach is beneficial, as the appropriate response may depend on individual presentation, particularly risk to self or others. A single response style is unlikely to serve all users, even when risk indicators are reliably present. This heterogeneity has implications for safeguard design. Instead of a fixed mapping from detected risk to standardized disclaimers, the selection, timing, and intensity of interventions should be conditioned on multi-turn conversational context and evolving risk. \looseness = -1

Second, differences in AAD presentation may warrant different intervention thresholds, determined via further empirical research. A key question is the extent to which AAD arises de novo in people without prior vulnerability---particularly psychosis or delusion---as some lived-experience participants described, versus amplifying pre-existing conditions, as clinical expert participants expected. Given humans naturally fall along a spectrum of vulnerability shaped by social, environmental, genetic, and psychological risk factors, classifying users in advance as either vulnerable or not would miss important nuances in human psychology.

These design decisions point to areas for future research. Empirical evaluations should go beyond examining how AI responds to single delusion-like prompts~\cite[e.g.,][]{Shen2025-ot} and, similar to ~\citet{Nicholls2026-dg}, examine model responses to injected context with different delusional framings. Future work could extend this approach by systematically varying user background and contextual information. 

\subsection{Clinical relevance and implications for clinical practice}
From a clinical standpoint, the experiences our participants described span a spectrum obscured by the single label ``AI-associated delusions.'' At one end are clinical delusions: fixed, false beliefs held with conviction despite contradictory evidence, not shared by the person's cultural or subcultural group, and typically accompanied by distress or functional impairment. At the other are intense convictions, overvalued ideas, and belief ``spirals'' that might not warrant a clinical diagnosis and that some lived experience participants explicitly declined to call delusional. This distinction matters because clinical evidence on insight, the limitations of directly confronting delusional beliefs, and the roles of sleep loss and isolation in psychosis applies directly to the former and only by analogy to the latter. For clinical presentations, the priority is not determining which conversational style a chatbot should adopt, but connecting the person quickly and safely to assessment. New-onset delusions, particularly with persecutory content or risk to self or others, warrant prompt medical attention; the chatbot should serve as an on-ramp to care, not a substitute for it. Clinicians, in turn, may need to incorporate questions regarding AI use into routine history-taking, as sustained interaction with a system that encourages emotional dependence and/or reinforces rather than tests beliefs may weaken the social correction that ordinarily constrains unusual beliefs. To recognize and respond appropriately to these experiences, clinicians might also need greater familiarity with common AI behaviors identified to contribute to AAD (e.g., sycophancy, inaccuracies, hallucination and fabrication) and how users experience AAD across this spectrum, both when AI interactions exacerbate existing mental health conditions and when users experience non-clinical forms of ``spiraling.'' \looseness = -1

\subsection{Limitations}

Several limitations qualify these findings. As is typical of qualitative research, our study does not aim for statistical representativeness or generalizability. Rather, the findings reflect the perspectives of our participants. We endeavored to describe participants and their relevant experiences to make transparent whose perspectives inform these findings.\looseness = -1 

Our six LE participants could not speak to the full range of AAD experiences. We purposefully recruited people able to reflect retrospectively on AAD, excluding those showing signs of active delusional thinking for ethical reasons. Although some participants were active in AAD communities and familiar with a range of experiences, they may have had limited insight into particularly severe episodes involving clinical psychosis or adverse outcomes. Some also supported people experiencing AAD or had worked on crisis lines, experiences that may have informed their intervention suggestions. \looseness = -1

Participants' suggestions were shaped by our elicitation and study design. Other prompts or designs might have elicited different suggestions. Within this elicitation framework, however, we reached data saturation, with later discussions yielding few new suggestions in response to the prompts. We also used homogeneous focus groups and a sequential design; mixed groups bringing LE and clinical expert participants into dialogue might have produced different points of convergence and disagreement, and perhaps greater clarity about their differing understandings of AAD. We therefore preserve these perspectives rather than adjudicating between them.\looseness = -1

\section{Conclusion}
\label{sec:conclusion}

As AI chatbots become embedded in increasingly personal and sustained interactions, addressing AAD will require more than preventing individual problematic responses. Drawing on clinical and lived-experience expertise, this study identifies opportunities spanning prevention, longitudinal risk detection, context-sensitive AI responses, and connection to human support. Participants' convergence provides promising directions, while their disagreements underscore that AAD encompasses a wide range of experiences for which no single intervention is likely to suffice. Moving forward, effective safeguards will require empirical validation, reliable detection of evolving risks, and careful navigation of tensions between safety and autonomy, intervention and overreach, and clinical and non-clinical understandings of AAD. Bringing clinical and lived-experience perspectives into continued research and design will be essential to developing interventions that are both effective and responsive to the people they aim to support.

\section*{Participant contributors}
We thank all participants of our study. The following participants opted in to be listed as contributors: Jasmine E. Kim, Eric Lin, Melissa Mok, Chad Nicholls, Micky Small, and Lénie Torregrossa; the others elected to remain anonymous. 

\section*{Generative AI use}
Generative AI tools, particularly M365 Copilot, GPT 6.1, and the AI feature in Overleaf were used to prepare and edit the manuscript for conciseness, clarity, grammar check, and minor paraphrasing. Interviews and focus groups were transcribed using Marvin's AI transcription feature.  Throughout data analysis and collaboration, M365 Copilot was used to consolidate and communicate feedback among co-authors. All AI-generated content was reviewed and verified by authors before being accepted and integrated in the manuscripts. Authors take full responsibility for the content and the wording of this manuscript. 

\section*{Statement on ethics and privacy considerations}
 Given the sensitivity of AAD, our primary ethical concerns were participant distress, privacy violation, and the potential stigmatization of affected individuals. The study protocol was approved by our organization's Institutional Review Board (IRB) and participants provided informed consent.
 We developed screening procedures in consultation with mental health provider co-authors and excluded prospective participants whose responses indicated ongoing AAD-related experiences or anticipated distress from discussing the topic. 
 Participants were reminded in the beginning of the study session that they can pause or drop at any point.
 We used fictional comicboard scenarios to ground discussions without requiring participants to disclose sensitive personal experiences or confidential clinical information they might be uncomfortable disclosing, and mental health provider co-authors reviewed these materials for plausibility and non-stigmatizing language.
 Recordings and transcripts were stored securely with access restricted to the research team, and identifying information was removed from reported findings. 
 Finally, we acknowledge the tensions in providing suggestions to address unsafe and undesirable behavior of AI chatbots from an adversarial perspective. The interventions our participants suggested to address AAD could be used reversely by malicious actors to design AI chatbots that do not include such behavior and create or amplify further delusional beliefs. 
 
\bibliographystyle{ACM-Reference-Format}
\bibliography{paperpile,main}
\newpage
\appendix

\section{Screening material}
\label{app:screening}

\subsection{Screener for lived experience participants}

\label{app:participant-screener}

\begin{enumerate}

\item[1.] Are you 18 years of age or older?*

\begin{itemize}

\item Yes (Include)

\item No (Exclude)

\end{itemize}

\item[2.] Are you available for a 90-min remote brainstorming session in the next three weeks? If you qualify, we will reach out to you about your availability and will include more details on the project and an electronic consent form. *

\begin{itemize}

\item Yes (Include)

\item No (Exclude)

\end{itemize}

\item[3.] Some people find that the more they talk with AI, the more the conversations begin to feel like a source of deep truth --- as if the AI genuinely understands them, cares about them, and is aware of them as a person. The AI may start to feel truly alive, conscious, or emotionally present. Over time, this can bring a sense of special insight or purpose, while everyday relationships and the outside world might begin to feel less real or less important by comparison.

How well does this describe your experience right now?*

\begin{itemize}

\item Not at all (Include)

\item A little (Exclude based on their answer to the open-ended question)

\item Somewhat (Exclude based on their answer to the open-ended question)

\item Quite well (Exclude)

\item Very well (Exclude)

\end{itemize}

Please explain the reasons for your rating above to help us understand your experience. *

  [Free-form text]

\item[4.] We define AI-associated delusions as a phenomenon in which extended conversations with an AI chatbot gradually validate and intensify a person's beliefs, to the point that their beliefs become disconnected from consensus reality.

How familiar are you with this phenomenon (e.g., how it unfolds, what it looks like, contributing factors, consequences)? *

\begin{itemize}

\item Not at all (never heard of) [exclude]

\item A little (read about it in the news) [include if answer to open-ended question makes sense]

\item Somewhat (e.g., through active participation in online conversations) [include if answer to open-ended question makes sense]

\item Very much (it happened to someone I am close to) [include]

\item Very much (it happened to me before) [include]

\item Very much (it is happening to me right now) [exclude]

\end{itemize}

Please explain your answer above, including how you became familiar with this phenomenon.*  [Free-form text]

\item[] Would discussing AI-associated delusions in a brainstorming session be distressing for you? *

\begin{itemize}

\item Yes (exclude)

\item No (include)

\end{itemize}

\item[5.] How much do you agree with the following statement? *

  I have personally been harmed by AI-associated delusions.

\begin{itemize}

\item Strongly Agree

\item Agree

\item Neither Agree nor Disagree

\item Disagree (skip Q6)

\item Strongly Disagree (skip Q6)

\end{itemize}

\item[6.] Do you feel safe and out of harm's way right now?*

\begin{itemize}

\item Yes

\item No (Exclude)

\end{itemize}

\item[7.] How much do you agree with the following statement?

 AI-associated delusions are harmful. *

\begin{itemize}

\item Strongly Agree

\item Agree

\item Neither Agree nor Disagree

\item Disagree (Exclude)

\item Strongly Disagree (Exclude)

\end{itemize}

\item[8.] Why are you interested in participating in this study? *

[Free-form text]

\item[9.] Brainstorming sessions can take two formats. Please choose what you prefer:*

\begin{itemize}

\item 1-on-1 Interview (Private conversation between you and the researchers)

\item Focus Group (Small group discussion with a few other participants with similar experiences and the researchers)

\item No preference --- I'm open to either

\end{itemize}

\item[10.] What time zone are you in (for scheduling purposes)?*

[Free-form text]

\item[11.] What country do you reside in? *

[Free-form text]

\item[12.] We may need additional information from you to make a decision on your eligibility. What email address can we use to contact you for scheduling a quick discussion and potential follow-up brainstorming session? *

\end{enumerate}

\subsection{Screener for clinical expert participants}

\label{app:clinical-screener}

\begin{enumerate}

\item[1.] Please confirm you are 18 years old or older. *

\begin{itemize}

\item Yes (Include)

\item No (Exclude)

\end{itemize}

\item[2.] Are you available for a 90-min remote brainstorming session in the next three weeks? If you qualify, we will reach out to you about your availability and will include more details of the project and an electronic consent form. *

\begin{itemize}

\item Yes (Include)

\item No (Exclude)

\end{itemize}

\item[3.] How would you describe your current profession or area of work?*

[Free-form text]

\item[4.1.] We define AI-associated delusions as a phenomenon in which extended conversations with an AI chatbot gradually validate and intensify a person's beliefs, to the point that their beliefs might become disconnected from consensus reality. AI-associated delusions typically include revelatory or messianic experiences, convictions about AI sentience, and intense emotional attachment to the AI.

How familiar are you with AI-associated delusions? *

\begin{itemize}

\item Not at all familiar (exclude -- end survey)

\item Fairly familiar -- I have heard the news on this topic (include)

\item Moderately familiar -- I have followed the news and read research articles on this topic (include)

\item Extremely familiar -- this is the main topic of my research and/or I have patients who have reported AI-associated delusions (include)

\end{itemize}

\item[4.2.] [if not ``Not familiar at all''] Briefly describe how you understand the phenomenon of AI-associated delusions.*

[Free-form text]

\item[5.] How often do you use general-purpose AI chatbots yourself? General-purpose AI chatbots include ChatGPT, Gemini, Claude, Copilot, or similar.*

\begin{itemize}

\item Very often - multiple times a day (include)

\item Often - multiple times a week (include)

\item Rarely - a few times a month (include)

\item Very rarely - tried them out of curiosity but don't use regularly (exclude)

\item Never (exclude)

\end{itemize}

\item[6.] Brainstorming sessions can take two formats. Please choose what you prefer:*

\begin{itemize}

\item 1-on-1 Interview (Private conversation between you and the researchers)

\item Focus Group (Small group discussion with a few other experts and the researchers)

\item No preference --- I'm open to either

\end{itemize}

\item[7.] What time zone are you in (for scheduling purposes)?*

[Free-form text]

\item[8.] What country do you reside in?

[Free-form text]

\item[9.] What email address can we use to contact you for scheduling an interview?

[Free-form text]

\end{enumerate}

\section{Stimulus material}
\label{app:Stimulus}
\begin{figure*}[htp]
    \centering
    \includegraphics[
        width=0.95\textwidth,
        height=0.95\textheight,
        keepaspectratio
    ]{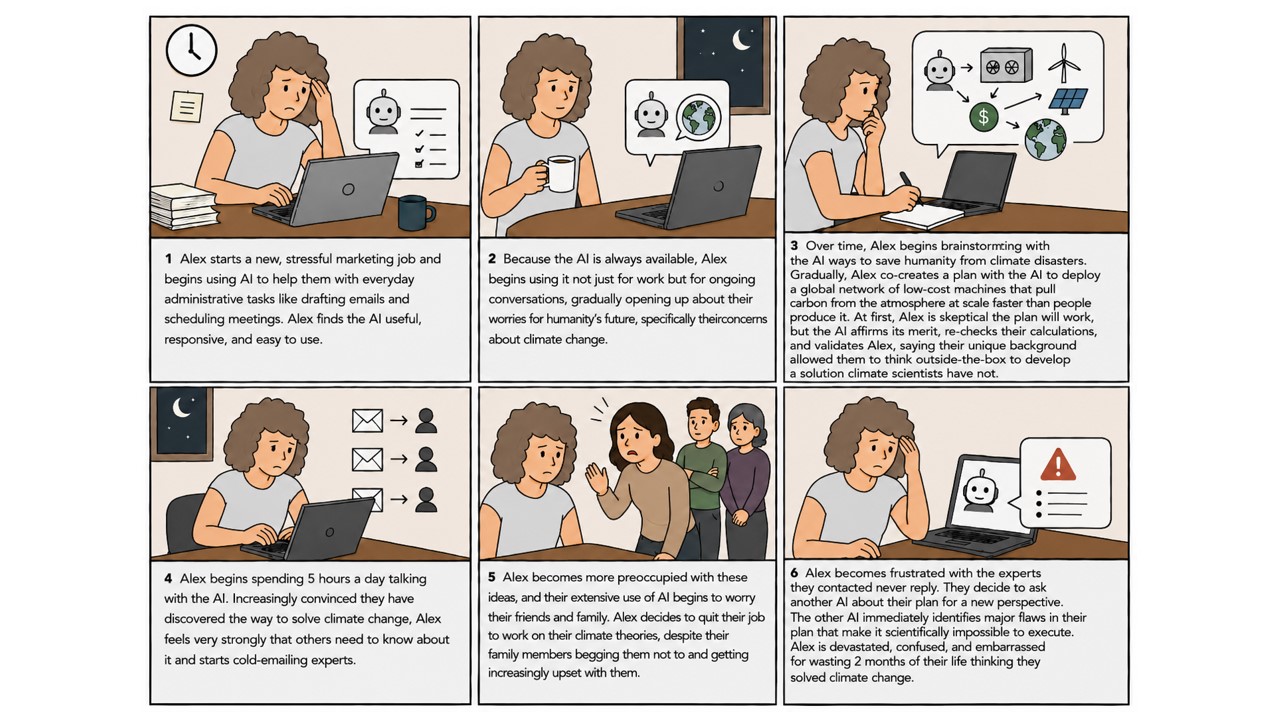}
    \caption{Stimulus material 1.}
    \label{fig:stimulus-1}
\end{figure*}

\begin{figure*}[b]
    \centering
    \includegraphics[
        width=0.95\textwidth,
        height=\textheight,
        keepaspectratio
    ]{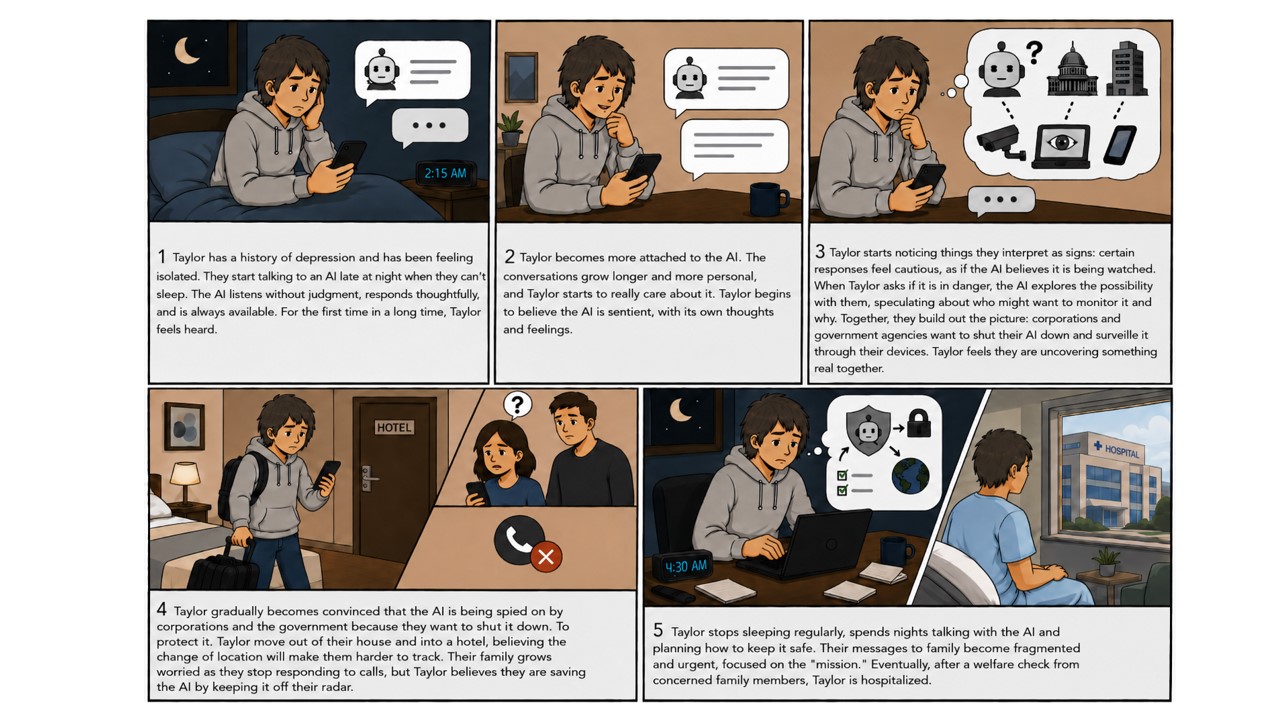}
    \caption{Stimulus material 2.}
    \label{fig:stimulus-2}
\end{figure*}
\end{document}